\documentclass[11pt,a4paper]{article}
\usepackage[margin=26mm,top=22mm,bottom=22mm,headheight=14pt]{geometry}
\usepackage{mathptmx,amsmath,amssymb,graphicx,xcolor,hyperref}
\definecolor{ink}{RGB}{19,54,76}\definecolor{sea}{RGB}{0,96,98}
\hypersetup{colorlinks=true,urlcolor=sea,citecolor=sea,linkcolor=ink,pdftitle={The mathematics of jamming: A tutorial},pdfauthor={Alessio Zaccone}}
\newcommand{\fig}[3]{\par\medskip\noindent\begin{minipage}{\linewidth}\centering\includegraphics[width=#1\linewidth]{#2}\par\smallskip\refstepcounter{figure}\raggedright\small\textbf{Figure \thefigure.} #3\end{minipage}\par\medskip}
\newcommand{\sub}[1]{\par\medskip\noindent{\large\bfseries\color{ink}#1}\par\nobreak\smallskip\noindent}
\newcommand{\pg}[1]{\clearpage\section{#1}}
\newcommand{\X}{\boldsymbol{\Xi}}\newcommand{\uu}{\mathbf u}
\newcommand{\n}{\mathbf n}\newcommand{\av}[1]{\left\langle #1\right\rangle}
\newcommand{\dz}{\Delta z}\newcommand{\dd}{\,{\rm d}}
\newcommand{\doi}[1]{\href{https://doi.org/#1}{doi:\nolinkurl{#1}}}
\newcommand{\ringr}{\mathring{\mathbf r}}
\begin{document}
\thispagestyle{plain}
\begin{center}
{\LARGE\bfseries The mathematics of jamming: A tutorial\par}\vspace{9pt}
{\large Alessio Zaccone}\\[4pt]
{\small Department of Physics A. Pontremoli, University of Milan, Italy}\\
{\small\href{mailto:alessio.zaccone@unimi.it}{alessio.zaccone@unimi.it}}
\end{center}
\begin{abstract}
A packing of frictionless harmonic spheres at the onset of jamming can sustain an isotropic pressure increment, whereas its shear modulus vanishes in the thermodynamic limit. How can the very same contacts give rise to these two apparently contradictory properties? We calculate the forces generated by an imposed strain and follow the particles as they recover mechanical equilibrium. For an isotropic random network in three dimensions the calculation gives $G=(N/V)\kappa R_0^2(z-6)/30$ [\href{https://doi.org/10.1103/PhysRevB.83.184205}{A. Zaccone and E. Scossa-Romano, Phys. Rev. B \textbf{83}, 184205 (2011)}]. We derive the prefactor, identify an ideal network ensemble in which the result holds exactly on average up to a finite-size correction, and compare with numerical minimization and published data for spheres. We examine the role of angular correlations and force balance in the bulk modulus. We derive the complex shear modulus, stress relaxation and creep from the affine-force correlator and show how a soft mode appears in strain-controlled and stress-controlled measurements.
\end{abstract}
\section{When does a collection of particles become a solid?}
Pour a small quantity of frictionless beads into a box in the absence of gravity. If we displace one wall very slowly, the beads can move into the available space. Upon increasing their number, we eventually encounter a very different situation. Further displacement of the wall requires us to deform the beads themselves. For soft particles, the force necessary to do so provides a direct measurement of rigidity \cite{oh,van,jap}.

\noindent\begin{minipage}{.45\linewidth}\centering\includegraphics[width=.97\linewidth]{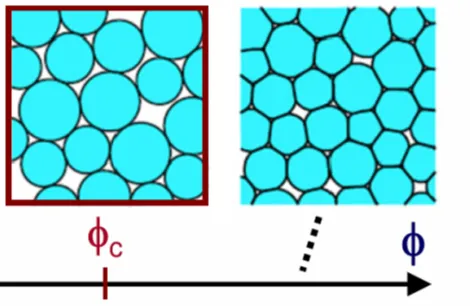}\end{minipage}\hfill
\begin{minipage}{.51\linewidth}\small\refstepcounter{figure}\textbf{Figure \thefigure.} Compression of soft particles. At $\phi_c\equiv\phi_J$ a load-bearing network forms. Above $\phi_J$ the particles deform and make additional contacts. Schematic supplied by the author. For background see van Hecke \cite{van}. See also Fig.~1 of Ref.~\cite{jap}, where the abscissa is $z$.\end{minipage}
\par\medskip
Consider a pair at centre-to-centre distance $r$ with contact distance $\sigma$. The simplest potential which describes the above experiment is
\begin{equation}
 U(r)=\tfrac12\kappa(\sigma-r)^2\Theta(\sigma-r).
\end{equation}
For $r<\sigma$ the magnitude of the repulsive force is $\kappa(\sigma-r)$. Thus, as the contact opens, the force tends continuously to zero while the stiffness on the compressed side remains equal to $\kappa$. This elementary observation is essential for understanding a finite bulk modulus at vanishing pressure.

\sub{How to use this tutorial}
Sections 2--5 derive the static moduli. Sections 6--11 compare networks, sphere packings and emulsions. Sections 12--14 develop the dynamics. Section 15 gives a numerical experiment that requires only a laptop. The derivations follow Chapters 2 and 3 of Ref.~\cite{book}, with the strain and spectral normalizations made explicit throughout.

\pg{Packing fraction, coordination and the Maxwell count}
For $N_{\rm tot}$ monodisperse spheres in three dimensions, the nominal volume fraction is $\phi=\pi N_{\rm tot}\sigma^3/(6V)$. It counts the undeformed particle volumes. In computing the coordination we remove rattlers, i.e.\ particles which do not belong to the rigid backbone, and denote the remaining number by $N$. With $M$ contacts we have
\begin{equation}
 z=\frac{1}{N}\sum_i z_i=\frac{2M}{N}.
\end{equation}
Each contact occurs in two lists of neighbours. The distinction between $N$ and $N_{\rm tot}$ matters when converting $\phi$ to the density of load-bearing particles.

\fig{.87}{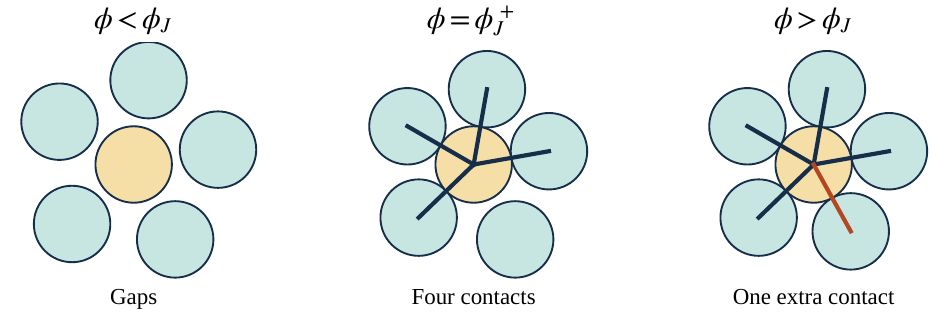}{Local view of the increase in $z$. The lines join centres in contact. The fifth contact (red) closes a pre-existing gap. The drawings count neighbours of one particle in two dimensions. Neither the local count nor this small cluster alone establishes global rigidity.}

\sub{What does one contact constrain?}
Let $\n_{ij}$ point from $i$ to $j$. For small displacements the change in distance is $\n_{ij}\cdot(\uu_j-\uu_i)$. A displacement perpendicular to the bond changes its length only to second order. Each frictionless, unstressed contact therefore supplies one scalar constraint to linear order. Collect these constraints into an $M\times dN$ matrix $B$, with entries $-\n_{ij}^{T}$ and $+\n_{ij}^{T}$ in the two particle blocks of row $ij$.

If $B$ has rank $r$, the number of zero modes is $N_0=dN-r$. A vector of bond tensions $\mathbf f$ with $B^T\mathbf f=0$ exerts no net force on any particle. Such vectors are called states of self stress. Their number is $N_s=M-r$. Subtracting these relations gives the Maxwell--Calladine identity \cite{lub}
\begin{equation}
 N_0-N_s=dN-M.
\end{equation}
In a fixed periodic cell with only the $d$ translations free, $M=dN-d+N_s$. At the onset of compression stability one state of self stress can suffice. In this case $z=2d-2(d-1)/N$. In the thermodynamic limit we recover $z_c=2d$. Requiring stability to all possible cell strains changes the finite-size count \cite{good}.

\sub{A finite system}
For $N=48$ in three dimensions the rank is at most 141. At $z=6$ there are 144 contacts. A rigid sample thus possesses three states of self stress. A nonzero modulus in such a small system at $z=6$ should come as no surprise.

The count determines a coordination, whereas the density at which the count is attained depends on the statistics of the gaps. For example, closing all gaps $h<\delta$ in a frozen geometry with gap density $C h^{-1/2}$ creates $2C\sqrt{\delta}$ neighbours per particle. Rearrangements and contact losses preclude inferring the actual exponent from this argument alone. We shall use the measured coordination law in Sec.~6.

\pg{Why does a particle move twice?}
Take an initially force-balanced configuration and impose a simple shear $x\mapsto x+\gamma y$. The first displacement of particle $i$ is $\gamma y_i\mathbf e_x$. If we now hold the boundaries fixed and allow the particles to relax, particle $i$ generally moves again. Its final position is
\begin{equation}
 \mathbf r_i(\gamma)=(I+\gamma\mathbf e_x\mathbf e_y^T)\mathbf r_i(0)+\uu_i^{\rm NA}(\gamma).
\end{equation}
The second displacement is nonaffine. It can be measured by subtracting the first term from the relaxed coordinates, with periodic images unwrapped and the arbitrary rigid translation removed. It can be completely reversible.

\fig{.97}{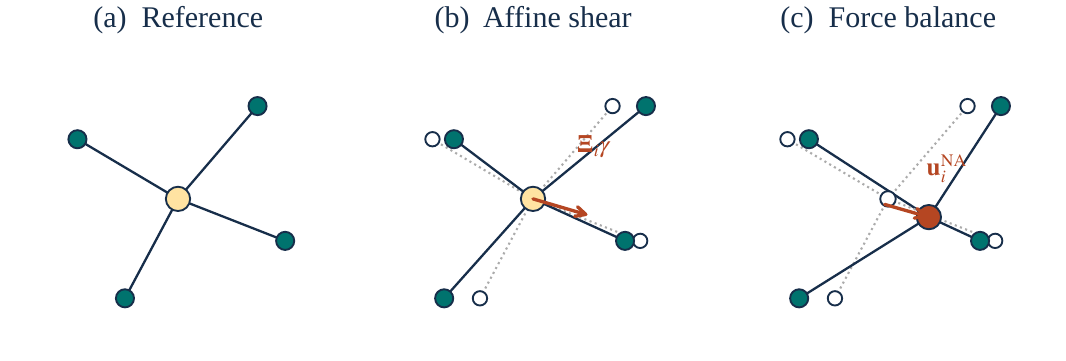}{The two displacements. The origin follows the affine trajectory of the central particle. Dotted bonds recall the reference cage. The affine deformation leaves an unbalanced force. The red site is the relaxed position relative to the open circle. Arrows are magnified. The local example holds the neighbours at their imposed positions.}

\sub{Computing the force imbalance}
Write the reference separation as $R_b\n_b$ for bond $b=ij$. The squared affine distance after shearing is $R_b^2(1+2\gamma n_xn_y+\gamma^2 n_y^2)$. Taking the square root to first order yields the extension $\gamma a_b$ with $a_b=R_b n_xn_y$. The force on $i$ points along $\n_{ij}$ for a stretched spring. Summing over the cage gives
\begin{equation}
 \mathbf f_i^{A}=\gamma\X_i,\qquad
 \X_i=\sum_j\kappa_{ij} R_{ij}\n_{ij} n_{ij,x}n_{ij,y}.
\end{equation}
Under inversion $\n\mapsto-\n$, the product $n_xn_y$ is invariant and $\n$ changes sign. Opposite identical bonds therefore cancel exactly. In an isotropic glass $\av{\X_i}=0$ by symmetry, yet $\av{|\X_i|^2}$ is generally positive. It is the latter fact which matters for elasticity \cite{mil16}.

\sub{A cage one can solve by hand}
Fix three identical springs of length $R$ along $\mathbf e_x,\mathbf e_y$ and $\n=(\mathbf e_x+\mathbf e_y)/\sqrt2$. Only the diagonal spring extends under affine shear. Hence $\X=\kappa R\n/2$. Moving the central site by $\uu$ produces the restoring force $-\kappa(I+\n\n^T)\uu$. Since $(I+\n\n^T)\n=2\n$, equilibrium requires $\uu=\gamma R\n/4$. The diagonal extension is halved. Both axial springs now change length as well.

The initial energy was $\kappa R^2\gamma^2/8$. The final extensions, in units of $\gamma R$, are $-1/(4\sqrt2),-1/(4\sqrt2),1/4$. Squaring and summing gives a final energy $\kappa R^2\gamma^2/16$. Half of the affine elastic energy has been released by a single particle. In a macroscopic solid every neighbour is free to do the same, subject to all the other bonds.

\pg{From the affine deformation to the shear modulus}
In the three-spring example the elastic energy after relaxation is one half of the energy calculated by displacing the neighbours affinely. Which of the two energies should we differentiate in order to obtain the shear modulus? In a quasistatic experiment the particles are in mechanical equilibrium each time we measure the stress. We must therefore find how the energy varies along a sequence of equilibrium configurations. It is instructive to do the calculation first with the particles constrained to move affinely. This will give us the reference energy from which to calculate the energy released by the internal displacements.

\sub{How the applied shear changes an interparticle distance}
Following Chap.~2, Sect.~2.3 of Ref.~\cite{book}, let $U=\sum_{i<j}v_{ij}(r_{ij})$, with the sum restricted to interacting pairs. Write $\mathbf R_{ij}=\mathbf R_j-\mathbf R_i=R_{ij}\n_{ij}$ in the undeformed solid and define $t_{ij}=v'_{ij}(R_{ij})$ and $\kappa_{ij}=v''_{ij}(R_{ij})$. These quantities refer to a single bond. Mechanical equilibrium requires the sum of the forces on each particle to vanish. It does not require each $t_{ij}$ to vanish.

We impose a shear by changing the angle between the two initially perpendicular material lines along $x$ and $y$. Rotate each line towards the other by $\gamma/2$, keeping their lengths fixed. With $c=\cos(\gamma/2)$ and $s=\sin(\gamma/2)$ the transformation in the shear plane is
\[
 F=\begin{pmatrix}c&s\\s&c\end{pmatrix},\qquad
 F^TF=\begin{pmatrix}1&\sin\gamma\\\sin\gamma&1\end{pmatrix}.
\]
The remaining coordinates are unchanged. Hence $r_{ij}^2=\mathbf R_{ij}^TF^TF\mathbf R_{ij}=R_{ij}^2(1+2n_{ij,x}n_{ij,y}\sin\gamma)$. Differentiating this identity once and twice, and evaluating at zero strain, gives
\begin{equation}\label{length}
 2R_{ij}r'_{ij}=2R_{ij}^2 n_{ij,x}n_{ij,y},\qquad
 2(r'_{ij})^2+2R_{ij}r''_{ij}=0 .
\end{equation}
Thus $r'_{ij}=R_{ij}n_{ij,x}n_{ij,y}$ and $r''_{ij}=-R_{ij}(n_{ij,x}n_{ij,y})^2$. The first derivative agrees with the simple shear of Fig.~3. To first order the two transformations differ by a rigid rotation. Their second derivatives need not agree, a distinction that matters if the bonds already carry forces.

\sub{The Born--Huang lattice sum}
The work required to extend a pair depends both on its stiffness and on the change of its length. Applying the chain rule twice at fixed reference positions gives
\begin{equation}\label{born}
 \begin{aligned}
 VG_A&=\left.\frac{\partial^2 U}{\partial\gamma^2}\right|_0
 =\sum_{i<j}\left[\kappa_{ij}(r'_{ij})^2+t_{ij}r''_{ij}\right]\\
 &=\sum_{i<j}(\kappa_{ij}R_{ij}^2-t_{ij}R_{ij})n_{ij,x}^2 n_{ij,y}^2 .
 \end{aligned}
\end{equation}
In what follows we consider the unstressed network associated with the contacts. Each spring is at its own rest length, so $t_{ij}=0$. Both shear conventions now give the same $G_A$. The term that survives is simply the sum of the energies of all the extended and compressed springs, divided by $V\gamma^2/2$.

This calculation would give the measured modulus if the forces on every particle still balanced after the affine step. Section~3 showed explicitly why they usually do not. To determine the missing displacement we must now let the positions vary while enforcing force balance.

\clearpage
\sub{Following a particle along the equilibrium path}
Let $\ringr_i(\gamma)$ denote the position of particle $i$ referred back to the undeformed cell, as in Eq.~(2.13) of Ref.~\cite{book}. The laboratory position is $\mathbf r_i(\gamma)=F(\gamma)\ringr_i(\gamma)$ and $\ringr_i(0)=\mathbf R_i$. Differentiating the product at $\gamma=0$, where $F=I$, gives
\begin{equation}\label{path}
 \frac{D\mathbf r_i}{D\gamma}=F'(0)\mathbf R_i+\frac{D\ringr_i}{D\gamma}.
\end{equation}
The first term is prescribed by the motion of the boundary. The second is determined by the interactions. In particular, if we stop after the affine step, the reduced coordinates $\ringr_i$ are unchanged. Their subsequent change at fixed boundary is precisely the nonaffine displacement, to first order in strain.

Write the energy as $U(\ringr_1,\ldots,\ringr_N;\gamma)$. To distinguish the two operations in Eq.~(\ref{path}), use $\partial_\gamma$ for differentiation at fixed reduced coordinates and $D/D\gamma$ for differentiation along the relaxed trajectory. With $I$ denoting a particle and a Cartesian component together, put $q_I=(\ringr_i)_\alpha$ and $\partial_I=\partial/\partial q_I$. For any observable $A$,
\[
 \frac{DA}{D\gamma}=\partial_\gamma A+\sum_J\partial_J A\,\frac{Dq_J}{D\gamma}.
\]
We have yet to determine the $dN$ derivatives on the right. Mechanical equilibrium supplies exactly the equations we need.

\sub{Why the inverse Hessian enters}
At each imposed strain the force conjugate to $q_I$ is $f_I=-\partial_I U=0$. Consider two neighbouring equilibria separated by $\dd\gamma$. Their force difference is zero. Applying the preceding chain rule to $f_I$ gives
\begin{equation}\label{balance}
 0=\frac{Df_I}{D\gamma}=
 \underbrace{-\partial_I\partial_\gamma U}_{\Xi_I}
 -\sum_J\underbrace{\partial_I\partial_J U}_{H_{IJ}}\frac{Dq_J}{D\gamma}.
\end{equation}
All derivatives are evaluated at the undeformed equilibrium. With this choice of sign, $\X\dd\gamma$ is the actual force imbalance generated by the affine step. The internal displacement produces the restoring force $-H\dd\mathbf q$. Equating their sum to zero yields
\[
 H\frac{D\mathbf q}{D\gamma}=\X,\qquad
 \uu\equiv\mathbf q(\gamma)-\mathbf q(0)=\gamma H^+\X+O(\gamma^2).
\]
Here a common translation leaves every distance invariant, so $H$ has $d$ translational zero modes. Since the affine forces occur in equal and opposite pairs, $\X$ has zero projection on each translation. We fix the centre of mass for equal masses and invert $H$ on the remaining stable subspace, denoting this inverse by $H^+$. We assume a fixed contact set and a mechanically stable branch throughout the calculation.

\sub{From the forces to the measured stress}
The work done in a quasistatic increment is $V\sigma_{xy}\dd\gamma$, with $V$ the reference volume. Applying the same differentiation rule to the energy gives
\begin{equation}\label{stress}
 V\sigma_{xy}=\frac{DU}{D\gamma}
 =\partial_\gamma U+\sum_I\underbrace{\partial_I U}_{0}\frac{Dq_I}{D\gamma}
 =\partial_\gamma U .
\end{equation}
Why, then, should relaxation affect the modulus? The last expression is still evaluated at the relaxed positions. Its value changes when these positions change. We must retain this dependence when differentiating the stress.

\clearpage
\sub{The work done by the affine forces during relaxation}
Differentiate the last member of Eq.~(\ref{stress}) along the equilibrium path. The mixed derivative which enters the result has already been calculated in Eq.~(\ref{balance}). Using equality of mixed partial derivatives, we obtain
\begin{equation}\label{relax}
 \begin{aligned}
 VG&=\frac{D}{D\gamma}(\partial_\gamma U)
 =\partial_\gamma^2 U+\sum_I(\partial_I\partial_\gamma U)\frac{Dq_I}{D\gamma}\\
 &=VG_A-\sum_{IJ}\Xi_I(H^+)_{IJ}\Xi_J .
 \end{aligned}
\end{equation}
This is the result of Eq.~(2.30) of Ref.~\cite{book} in our force convention \cite{lem,zsr}. We denote the positive magnitude of the reduction by $G_{\rm NA}=\X^TH^+\X/V$, so that $G=G_A-G_{\rm NA}$. To see physically where the minus sign comes from, expand the energy about the affine configuration at fixed small $\gamma$,
\[
 U(\uu,\gamma)-U(\mathbf 0,\gamma)
 =-\gamma\X^T\uu+\tfrac12\uu^TH\uu+O(\gamma^3),\qquad \uu=O(\gamma).
\]
At equilibrium $H\uu=\gamma\X$ to first order. The elastic cost of the internal displacement is therefore one half of $\gamma\X^T\uu$. The net energy change is $-\gamma^2\X^TH^+\X/2$. This is precisely the energy released in the example of Sec.~3, now with every particle free to move.

\sub{Calculating the force field from the same pair potential}
To evaluate Eq.~(\ref{relax}) we need the components of $\X$. For one pair, $\partial_I\partial_\gamma v_{ij}=\kappa_{ij}(\partial_I r_{ij})(\partial_\gamma r_{ij})+t_{ij}\partial_I\partial_\gamma r_{ij}$. The second term vanishes for our relaxed springs. At the reference configuration $\partial r_{ij}/\partial q_{k\alpha}=(\delta_{kj}-\delta_{ki})n_{ij,\alpha}$. Inserting Eq.~(\ref{length}) therefore gives
\begin{equation}\label{field}
 \Xi_{i\alpha}=\sum_j\kappa_{ij}R_{ij}n_{ij,\alpha}n_{ij,x}n_{ij,y}.
\end{equation}
The sign follows because $\n_{ij}$ points from $i$ to $j$. Thus the force inferred by inspection in Sec.~3 is exactly the mixed energy derivative required in the general calculation.

For the Hessian the same differentiation gives a contribution $\kappa_{ij}(\partial_I r_{ij})(\partial_J r_{ij})$ per bond. Hence $H_{ii}=\sum_j\kappa_{ij}\n_{ij}\n_{ij}^T$ and $H_{ij}=-\kappa_{ij}\n_{ij}\n_{ij}^T$ for bonded neighbours. Each block row sums to zero, as required by translational invariance.

\sub{Which displacements release the energy?}
The Hessian is real and symmetric. Choose its eigenvectors $\mathbf v_p$ orthonormal, with $H\mathbf v_p=\lambda_p\mathbf v_p$. Expand both the driving force and the unknown displacement per unit strain in this same basis,
\[
 \X=\sum_p\Xi_p\mathbf v_p,\qquad
 \Xi_p=\sum_i\mathbf v_{p,i}\cdot\X_i,\qquad
 \frac{D\mathbf q}{D\gamma}=\sum_p b_p\mathbf v_p .
\]
Substitution into Eq.~(\ref{balance}) gives $\sum_p\lambda_p b_p\mathbf v_p=\sum_p\Xi_p\mathbf v_p$. Taking the scalar product with $\mathbf v_r$ selects one term on each side, so that $b_r=\Xi_r/\lambda_r$ for $\lambda_r>0$. Hence the work term in Eq.~(\ref{relax}) is $\X^T D\mathbf q/D\gamma=\sum_p\Xi_p b_p$. Omitting translations, we arrive at
\begin{equation}\label{modes}
 G=G_A-\frac1V\sum_{\lambda_p>0}\frac{|\Xi_p|^2}{\lambda_p}.
\end{equation}
A mode contributes through both its compliance $1/\lambda_p$ and the squared force acting along it. Our next task is to calculate this force projection for the same ensemble of bonds used to calculate $G_A$.

\pg{The shear modulus of an isotropic random network}
We now specialize Eq.~(\ref{modes}) to a three-dimensional network of $N$ particles joined by $M=Nz/2$ springs of stiffness $\kappa$ and rest length $R_0$. We first follow the orientational approximation of Zaccone and Scossa-Romano \cite{zsr} and Sect.~2.4.2 of Ref.~\cite{book}. For clarity we calculate the two terms in the modulus separately and in the same units, $S=(N/V)\kappa R_0^2$.

\sub{The affine contribution}
Choose the polar axis along $x$. The solid-angle measure $\sin\theta\,\dd\theta\,\dd\varphi/(4\pi)$ gives a uniform distribution of $n_x=\cos\theta$ on $[-1,1]$. Thus $\av{n_x^2}=1/3$ and $\av{n_x^4}=1/5$. Multiplying $n_x^2+n_y^2+n_z^2=1$ by $n_x^2$ and averaging, we obtain
\[
 \frac13=\frac15+2\av{n_x^2n_y^2},\qquad
 \av{n_x^2n_y^2}=\frac1{15}.
\]
The two mixed moments are equal by isotropy. Equation~(\ref{born}) then gives
\[
 G_A=\frac{\kappa R_0^2}{V}\frac{Nz}{2}\frac1{15}=S\frac{z}{30}.
\]
The denominator 30 is now accounted for. The remaining question is how much of this affine stiffness survives mechanical equilibration.

\sub{The nonaffine contribution}
The eigenvectors in Eq.~(\ref{modes}) depend on the very bond directions that determine $\X$. To proceed analytically, replace $\n_{ij}\n_{ij}^T$ by its isotropic mean $I/3$ in the Hessian blocks derived above, leaving the connectivity unchanged. Denote the adjacency matrix by $c_{ij}$ and put $L_{ij}=z_i\delta_{ij}-c_{ij}$. The approximate Hessian is $(\kappa/3)L\otimes I$. Each normalized eigenvector $\mathbf w_p$ of $L$, of eigenvalue $\ell_p$, thus yields three polarizations $\mathbf w_p\otimes\mathbf e_\alpha$, all with stiffness $\lambda_p=\kappa\ell_p/3$.

We must retain the fluctuations of the force field since its vector average is zero. Inserting Eq.~(\ref{field}) into the projection and combining the equal and opposite forces on the two ends of each bond $b=ij$ gives
\[
 \Xi_{p\alpha}=\kappa R_0\sum_{b=ij}(w_{pi}-w_{pj})n_{b,\alpha}n_{b,x}n_{b,y}.
\]
Squaring produces terms involving the same bond and terms involving distinct bonds. For independent orientations the latter average to zero because each factor is odd under reversal of its own direction. Summing the former over the three polarizations uses $\sum_\alpha n_{b,\alpha}^2=1$. Hence
\[
 \sum_\alpha\av{|\Xi_{p\alpha}|^2}
 =\frac{\kappa^2R_0^2}{15}\sum_{b=ij}(w_{pi}-w_{pj})^2
 =\frac{\kappa^2 R_0^2}{15}\ell_p .
\]
The last sum is $\mathbf w_p^TL\mathbf w_p=\ell_p$. In a connected graph only the uniform eigenvector of $L$ has zero eigenvalue. Its three polarizations are the translations already excluded in Eq.~(\ref{modes}). Thus
\[
 G_{\rm NA}=\frac1V\sum_{p=1}^{N-1}
 \frac{\kappa^2 R_0^2\ell_p/15}{\kappa\ell_p/3}
 =S\left(1-\frac1N\right)\frac15 .
\]
The factor $\ell_p$ cancels for each $p$. As $N\to\infty$ the reduction is $S/5=6S/30$. Subtracting it gives
\begin{equation}\label{zsr3}
 \boxed{G=S\frac{z}{30}-S\frac6{30}=\frac1{30}\frac NV\kappa R_0^2(z-6).}
\end{equation}
This is Eq.~(17) of Ref.~\cite{zsr} and Eq.~(2.50) of Ref.~\cite{book}. The value six has emerged from the relaxation calculation independently of the constraint count in Sec.~2.

\clearpage
\sub{Putting shear and compression on the same footing}
At $z=6.3$, Eq.~(\ref{zsr3}) gives $G/S=0.210-0.200=0.010$. More than 95 per cent of the affine energy is released upon relaxation. Is the cancellation equally effective under compression? To answer this question we need to change what the boundary does to each bond while leaving the internal force constants unchanged.

Let $\epsilon$ denote either the engineering shear $\gamma$ or the relative volume change $\theta=\Delta V/V$. The length of a bond under uniform dilation changes by $R_b[(1+\theta)^{1/d}-1]=R_b\theta/d+O(\theta^2)$. Comparing with Eq.~(\ref{length}), write the affine extension as $a_b\epsilon$, with
\begin{equation}\label{load}
 a_b=R_b g_b,\qquad
 g_b=n_{b,x}n_{b,y}\ \text{in shear},\qquad g_b=1/d\ \text{in dilation}.
\end{equation}
The nonaffine displacements change the same length by $\n_b\cdot(\uu_j-\uu_i)=(B\uu)_b$, where $B$ was constructed in Sec.~2. The total extension is the sum of these two changes. Squaring it for each spring and adding over bonds, with $k$ the diagonal matrix of spring constants, gives
\begin{equation}\label{energy}
 U^{(2)}=\tfrac12(B\uu+\mathbf a\epsilon)^Tk(B\uu+\mathbf a\epsilon)
 =\tfrac12\uu^TH\uu-\epsilon\X^T\uu+\tfrac12 VC_A\epsilon^2 .
\end{equation}
Matching powers of $\uu$ and $\epsilon$ identifies the three derivatives used in Sec.~4,
\begin{equation}\label{matrices}
 H=B^TkB,\qquad \X=-B^Tk\mathbf a,\qquad C_A=\mathbf a^Tk\mathbf a/V .
\end{equation}
This provides a direct numerical implementation of the material derivative calculation. The Hessian is common to both experiments. The force field changes because the imposed extensions change sign from bond to bond under shear, whereas under dilation they all have the same sign.

\sub{Repeating the angular average in $d$ dimensions}
For equal springs put $A_g=\av{g_b^2}$. The bond count gives $C_A/S=zA_g/2$. In the preceding projection calculation replace $1/15$ by $A_g$ and the eigenvalue by $\kappa\ell_p/d$. Summing over the $N-1$ nonuniform eigenvectors yields
\begin{equation}
 \frac{C_{\rm NA}}{S}=\frac{N-1}{N}\,d A_g,\qquad
 \frac{C}{S}\longrightarrow\frac{A_g}{2}(z-2d).
\end{equation}
For dilation $A_g=1/d^2$. For shear write $a=\av{n_x^4}$ and $b=\av{n_x^2n_y^2}$. Isotropy under a rotation by $45^\circ$ gives $a=\av{[(n_x+n_y)/\sqrt2]^4}=(2a+6b)/4$, so $a=3b$. Averaging $(\sum_\alpha n_\alpha^2)^2=1$ now gives $1=da+d(d-1)b=d(d+2)b$. Inserting these two averages gives the rigid-branch result
\begin{equation}\label{law}
 \boxed{\frac{G}{S}=\frac{z-2d}{2d(d+2)},\qquad \frac{K}{S}=\frac{z-2d}{2d^2}\quad(N\to\infty).}
\end{equation}
For independent directions both moduli vanish at $z=2d$. A compressed sphere packing retains a finite bulk modulus at jamming. We first examine how well the shear result works for spheres, then identify the assumption in the calculation which is particularly consequential for compression.

\pg{Reading the sphere-packing comparison quantitatively}
\noindent\begin{minipage}{.43\linewidth}\includegraphics[width=\linewidth]{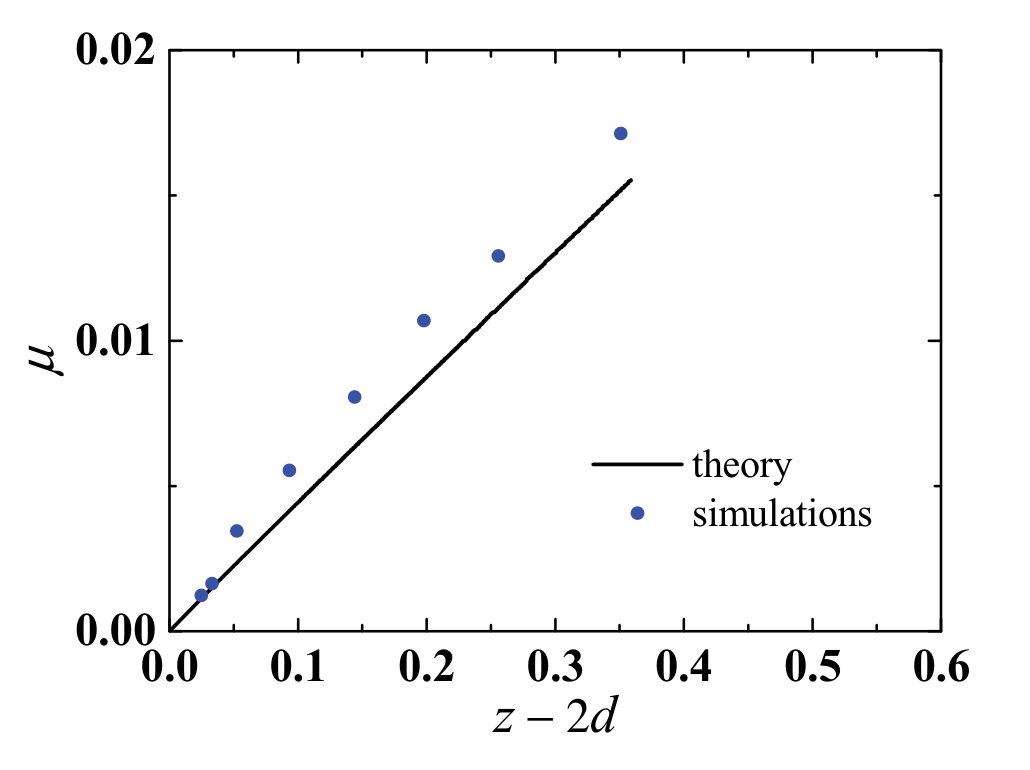}\end{minipage}\hfill
\begin{minipage}{.53\linewidth}\small\refstepcounter{figure}\textbf{Figure \thefigure.} Original Fig.~1 of Zaccone and Scossa-Romano \cite{zsr}, reproduced from the published article. The ordinate $\mu$ is $G$ in the present notation. The symbols are the simulations of O'Hern \textit{et al.} \cite{oh}. The line represents Eq.~(17) of Ref.~\cite{zsr}. The comparison was made without fitting the simulation points.\end{minipage}
\par\medskip
In a network we can add springs at fixed volume. In a packing, compression creates contacts by closing gaps between spheres. Both $z$ and the number density in Eq.~(\ref{zsr3}) then increase. With $R_0\simeq\sigma$ and neglecting the rattler correction, $N/V=6\phi/(\pi\sigma^3)$. Therefore, in three dimensions,
\begin{equation}
 \frac{G\sigma}{\kappa}=\frac{\phi}{5\pi}\dz,\qquad \dz=z-6 .
\end{equation}
Figure~4 gives the shear modulus and coordination number for each simulation point, but does not specify the corresponding packing fraction. How can we estimate $\phi$ independently of the measured modulus? For monodisperse harmonic spheres, Table I of Ref.~\cite{oh} gives a coordination amplitude $7.7\pm0.5$, exponent $0.51\pm0.04$ and intercept $5.98\pm0.02$. We take the representative values $A=7.7$, $\phi_J=0.640$, $z_c=6$ and the square-root exponent. Inverting $\dz=A(\phi-\phi_J)^{1/2}$ gives
\begin{equation}\label{density}
 \phi(z)=\phi_J+(\dz/A)^2,\qquad
 \frac{G\sigma}{\kappa}=\frac{\phi_J\dz}{5\pi}+\frac{\dz^3}{5\pi A^2}.
\end{equation}
\fig{.94}{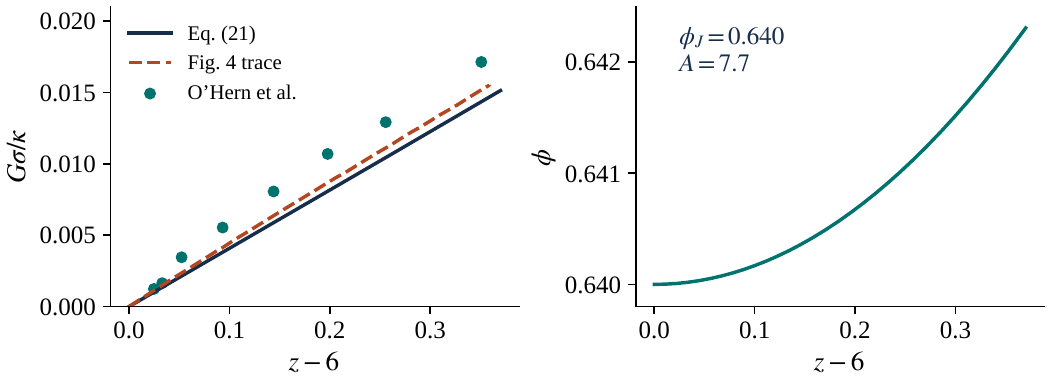}{Left, Eq.~(\ref{density}) (solid), with the original trace (dashed) and eight simulation points digitized from Fig.~4 \cite{code}. Right, the assumed density path. No shear data enter the solid curve.}

At $\dz=0.359$ the packing fraction is about $0.6422$. The change of density raises the leading prediction by only $0.34\%$. We obtain $0.01468$ compared with about $0.01552$ at the end of the printed line. The simulated moduli lie systematically above the solid line. The density change alone cannot account for this difference. The small change in density cannot explain this systematic difference.

Substituting $\dz=A(\phi-\phi_J)^{1/2}$ in the leading term of Eq.~(\ref{density}) gives $G\sim(\phi-\phi_J)^{1/2}$ for harmonic contacts. For a potential proportional to overlap to the power $\alpha$, the contact stiffness itself scales as overlap to the power $\alpha-2$. If typical overlaps vary linearly with excess density, the prediction becomes $G\sim(\phi-\phi_J)^{\alpha-3/2}$, giving a linear onset for Hertzian contacts.

\clearpage
\sub{Why do the sphere data lie above the random-network prediction?}
At the last simulation point in Fig.~5, $\dz=0.35094$ and $G\sigma/\kappa=0.01713$. Equation~(\ref{density}) gives $0.01434$ at the \emph{same} coordination. The excess is about 19 per cent of the prediction. This comparison concerns the symbols. The smaller difference between the two theoretical curves has a different origin.

The random-network calculation averages over the orientations of individual bonds and over pairs of bonds incident on the same particle. These are distinct operations. A macroscopically isotropic packing can have a perfectly uniform single-bond distribution $p(\n)=1/(4\pi)$ and a strongly nonuniform conditional distribution $p(\n'|\n)$. A sphere touching the central particle excludes a cone of directions for the next neighbour \cite{zt,sch}. The Born term samples the first distribution. The nonaffine term also samples the second.

\sub{A calculation of the shear cross term}
Write $\mathbf h(\n)=\n n_xn_y$. The force per unit shear on the central particle is $\kappa R_0\sum_j\mathbf h(\n_j)$. Before the inverse Hessian is applied, its mean square is
\begin{equation}
 \frac{\av{|\X_i|^2}}{\kappa^2R_0^2}
 =\frac{z_i}{15}+2\sum_{j<k}\av{c_{jk} n_{jx}n_{jy}n_{kx}n_{ky}},
 \qquad c_{jk}=\n_j\cdot\n_k .
\end{equation}
For fixed $c=\cos\psi$ write $\n'=c\n+\sqrt{1-c^2}\,\mathbf t$, with $\mathbf t$ a uniformly distributed unit vector in the plane normal to $\n$. In that plane $\av{\mathbf t}=0$ and $\av{t_x t_y}=-n_xn_y/2$. Consequently
\[
 \av{n'_x n'_y\mid\n,c}=\frac{3c^2-1}{2}n_xn_y,\qquad
 \av{\mathbf h(\n)\cdot\mathbf h(\n')\mid c}=\frac{c(3c^2-1)}{30}.
\]
For independent directions $c$ is uniform on $[-1,1]$ in three dimensions. The last expression is odd and integrates to zero. For equal touching spheres the angle must exceed or equal $60^\circ$. As a first estimate for a single pair, distribute the second neighbour uniformly over the accessible solid angle, as in the exclusion-cone construction of Fig.~8. Then
\begin{equation}
 \av{\mathbf h\cdot\mathbf h'}_{\rm cone}=
 \frac{2}{3}\int_{-1}^{1/2}\frac{c(3c^2-1)}{30}\dd c
 =-\frac{7}{960}.
\end{equation}
Thus the two bonds together have a mean squared force in units of $(\kappa R_0)^2$ of $2/15-14/960$, about 11 per cent less than for two independent bonds. Nearly opposite neighbours tend to cancel each other's forces. A smaller force imbalance can reduce the energy released by relaxation and thereby \emph{increase} the shear modulus at a given $z$.

\sub{What can be inferred from Fig.~5?}
The sign is consistent with the data. The 11 per cent refers to a local force variance for two bonds. It cannot be used as a percentage correction to $G$. A many-particle packing has additional angular structure, and $\X$ and $H^+$ are correlated. To isolate the effect one would need the contact configurations, compute the full projected response, remove prestress at fixed geometry, and compare with randomized directions at fixed connectivity. The eight moduli alone cannot separate these contributions. In particular a constant positive shift of $G$ all the way to $z=6$ would spoil the vanishing shear modulus.

\pg{An exact average for an ideal random network}
The preceding calculation leaves two possibilities. The orientational approximation for $H$ may affect the prefactor, or the packing may violate the assumed independence of the directions. We can separate the two by keeping directions independent and treating $H$ exactly. Consider equal springs and define the projector onto the space of balanced tensions,
\begin{equation}
 P=I-B(B^TB)^+B^T .
\end{equation}
For $k=\kappa I$, stationarity of Eq.~(\ref{energy}) gives $B^TB\uu=-B^T\mathbf a\epsilon$. Minimization therefore removes the component of the imposed extension in the column space of $B$. Indeed, substituting $\uu=-B^+\mathbf a\epsilon$ leaves $\epsilon P\mathbf a$. Since $P^2=P=P^T$,
\begin{equation}\label{proj}
 C=\frac{\kappa}{V}\mathbf a^TP\mathbf a
 =\frac{\kappa}{V}\sum_{\alpha=1}^{N_s}(\mathbf s_\alpha\cdot\mathbf a)^2,
\end{equation}
where $\mathbf s_\alpha$ are orthonormal states of self stress \cite{lub}. For a network with no such states all imposed extensions can be relaxed. A state can contribute to one modulus and be orthogonal to the extension for another.

\sub{A useful symmetry of the disorder average}
Fix a graph and assign independent uniform directions to its edges. The edge labels $i,j$ are fixed. Take all reference lengths equal to $R_0$. This is a linear network model with random directions. Around a closed loop the vectors need not add to zero, so a single Euclidean embedding is generally impossible.

Reverse the direction on bond $b$ while leaving its end labels fixed. Row $b$ of $B$ changes sign, while $a_b$ is unchanged for both strains. If $D_b$ is the diagonal sign-change matrix, the transformed projector is $D_bPD_b$. The ensemble has exactly the same probability after this operation. Hence for $b\ne c$
\begin{equation}
 \av{a_bP_{bc}a_c}=-\av{a_bP_{bc}a_c}=0 .
\end{equation}
For the diagonal terms rotate all directions together. This merely rotates the displacement coordinates, leaving $P$ invariant. Conditional on the relative angles, the rotational average of $a_b^2$ is thus $R_0^2/[d(d+2)]$ in shear and $R_0^2/d^2$ in compression. Finally $\sum_b P_{bb}={\rm tr}\,P=N_s$. For rank $dN-d$ we have proved
\begin{equation}\label{exact}
 \boxed{\frac{\av G}{S}=\frac{z-2d+2d/N}{2d(d+2)},\qquad
 \frac{\av K}{S}=\frac{z-2d+2d/N}{2d^2}.}
\end{equation}
This establishes the precise sense in which there is perfect agreement with the isotropic theory. Even the prefactors follow exactly for the ensemble average, including the translational correction. No assumption of statistical independence between the projector and the bond strains was needed. The argument does not imply that individual mode couplings or the density of states of the isotropically averaged Hessian are exact.

\sub{Where the argument breaks down}
In a sphere packing, reversing one contact can place one neighbour inside another. Even for point particles with no hard core, the requirement that the bond vectors close around every loop restricts such a reversal. The next calculation separates these two issues by changing the directions while preserving every edge of the graph.

\pg{Numerical experiment on two ensembles of networks}
Equation~(\ref{exact}) gives an average at fixed connectivity. To test it we first construct a network in space, then keep the same pairs of nodes while resampling their bond directions. The example in Ref.~\cite{code} starts from 48 points placed uniformly in a periodic cube of volume 48. We order pairs according to their nearest-image distance and take the shortest $9N$ candidate bonds. A column-pivoted QR factorization of the transpose of the compatibility matrix, with weak random weights, selects $3N-3$ independent rows. The remaining bonds are added in random order. The procedure avoids floppy samples, at the price of selecting a particular ensemble of backbones.

\fig{1}{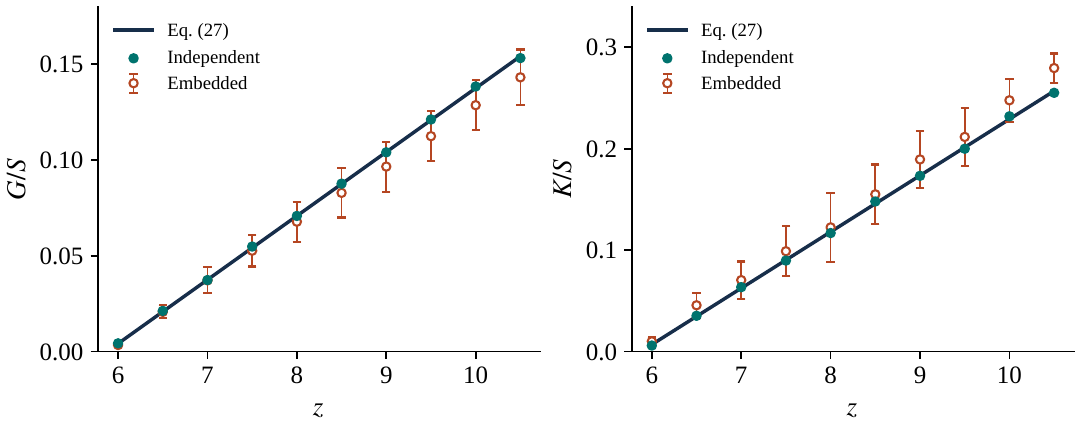}{Random networks in 3D. Open circles summarize the six embedded realizations of the GitHub calculation \cite{code} at each $z$ (mean and sample standard deviation). Filled circles give 240 independent orientation assignments per $z$ on these same topologies. The continuous lines are Eq.~(\ref{exact}) with $N=48$. No fitted parameters enter either panel.}

\sub{How close is the agreement?}
For embedded networks each spring is assigned its actual rest length. We use $S=(N/V)\kappa\av{R_b^2}_b$ separately for each graph. The three shears are supplemented by the two traceless diagonal strains with diagonal entries $(1,-1,0)/2$ and $(1,1,-2)/\sqrt{12}$. All five strain tensors have squared norm $1/2$. Averaging over them removes the arbitrary orientation of a small sample. In fact their mean squared extension per bond is exactly $R_b^2/15$.

In the second experiment we keep the connectivity and draw new independent directions, with $R_0=1$. Fixing one node removes the three translations. If $B_{\rm red}=QR$ is the resulting thin QR decomposition, $P\mathbf a=\mathbf a-Q(Q^T\mathbf a)$. This evaluates the minimum energy without diagonalizing $H$ or using Eq.~(\ref{exact}) as input.
\begin{center}
\small\begin{tabular}{lcc}
\hline
$z=8$ & $G/S$ & $K/S$\\ \hline
Infinite network, Eq.~(\ref{law}) & 0.06667 & 0.11111\\
Finite network, Eq.~(\ref{exact}) & 0.07083 & 0.11806\\
Independent directions, mean $\pm$ standard error & $0.07081\pm0.00039$ & $0.11686\pm0.00126$\\
Embedded networks, mean $\pm$ standard deviation & $0.06781\pm0.01036$ & $0.12248\pm0.03370$\\ \hline
\end{tabular}
\end{center}
Over ten coordination numbers the root-mean-square deviations of the independent-direction means from Eq.~(\ref{exact}) are $0.00050$ and $0.00148$, respectively. The agreement is essentially perfect on the scale of the graphs. The embedded networks exhibit larger deviations, particularly in compression. Successive points along one embedded series share a backbone and should not be treated as independent measurements.

\pg{Why does a packing resist compression so effectively?}
Equation~(\ref{proj}) tells us what to look for in a packing. A balanced force pattern can resist compression much more effectively than shear if its overlap with the two extension vectors in Eq.~(\ref{load}) is very different. Imagine first an isotropic expansion. All springs extend. Under a pure shear one diagonal of a square extends whereas the other contracts. The distinction survives orientational averaging through the \emph{signs} of the projections in Eq.~(\ref{proj}).

\fig{.82}{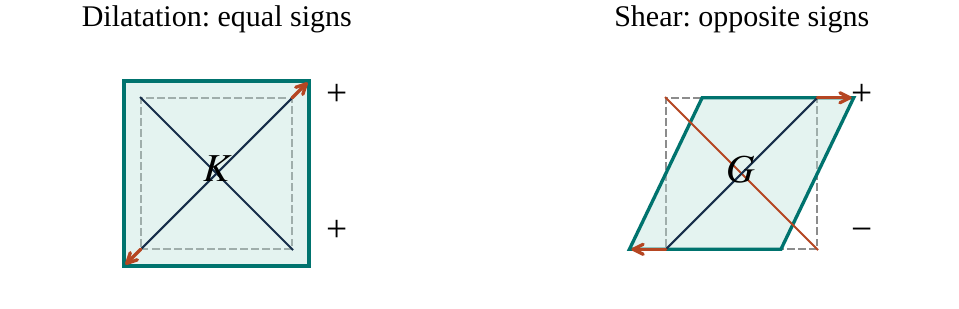}{The two experiments defining $K$ and $G$. Dashed lines indicate the reference cell. Signs refer to first-order extension of the two reference diagonals, shown for positive dilatation and positive shear. Compression reverses both signs on the left.}

Consider a normalized state of self stress with components of the same sign, proportional to the contact forces in a packing under pressure. For nearly equal separations its overlap with the compression vector has magnitude $(R_0/d)\sum_b |s_b|$. If the state is extended with comparable weights this is of order $R_0\sqrt{M}/d$. Squaring and dividing by $V$ yields a finite modulus. For shear the corresponding sum contains $n_xn_y$ and has cancellations. With isotropic, weakly correlated signs its typical magnitude is of order $R_0$, giving a contribution of order $1/V$. Anisotropic force chains can change this argument.

\sub{The same effect viewed from a single particle}
\fig{1}{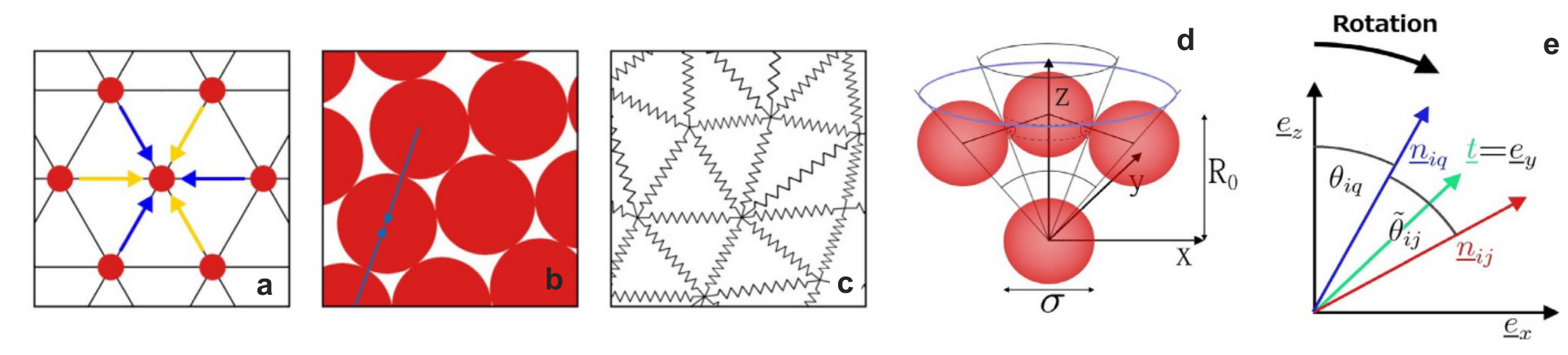}{Opposite neighbours, packings, networks, excluded cone and change of axes. From Schlegel \textit{et al.} \cite{sch}, Fig.~1, CC BY 4.0.}
Two neighbours of diameter $\sigma$ at distance $R_0$ from the centre cannot approach each other closer than $\sigma$. Their angular separation $\psi$ obeys
\begin{equation}
 2R_0\sin(\psi/2)\geq\sigma,\qquad
 \psi_{\min}=2\arcsin[\sigma/(2R_0)] .
\end{equation}
For touching equal spheres $\psi_{\min}=\pi/3$. In the approximation of a uniform distribution over the remaining solid angle, $c=\cos\psi$ is uniform on $[-1,1/2]$. Thus $\av c=-1/4$. The squared sum of the two unit vectors averages to $2+2\av c=3/2$, compared with 2 for independent bonds. This is a local reduction in the force imbalance under compression. The analogous shear cross term contains $c\,n_{ix}n_{iy}n_{jx}n_{jy}$ and is much less effective after angular averaging \cite{zt,sch}.

The two-neighbour estimate illustrates the mechanism. To obtain an elastic constant one must weight the forces by $H^+$ and respect the many-neighbour constraints. The exclusion of a cone alone cannot guarantee a positive, system-spanning state of self stress.

\pg{The ratio of the moduli and the Poisson effect}
The contrast between a finite $K$ and a vanishing $G$ can be measured by stretching a sample and recording its lateral contraction. Under uniaxial tension the lateral stress vanishes. Writing the axial strain as $e$ and each lateral strain as $-\nu_{\rm P}e$, isotropic elasticity gives $0=-2G\nu_{\rm P}e+\lambda_{\rm L}(1-2\nu_{\rm P})e$ in 3D. Since the Lam\'e coefficient is $\lambda_{\rm L}=K-2G/3$, we find
\begin{equation}
 \nu_{\rm P}=\frac{3K-2G}{2(3K+G)},\qquad
 \frac12-\nu_{\rm P}=\frac{3}{2(3K/G+1)}.
\end{equation}
For an ideal random network $K/G=5/3$ and $\nu_{\rm P}=1/4$ on the rigid side. At the point where both moduli vanish, the ratio is defined only as a limit. For a packing with $G\to0$ and $K\to K_0>0$, $K/G$ diverges and $\nu_{\rm P}\to1/2$. The approach to incompressibility is \emph{relative} to shear. The dimensional compressibility $1/K_0$ remains finite.

\fig{.92}{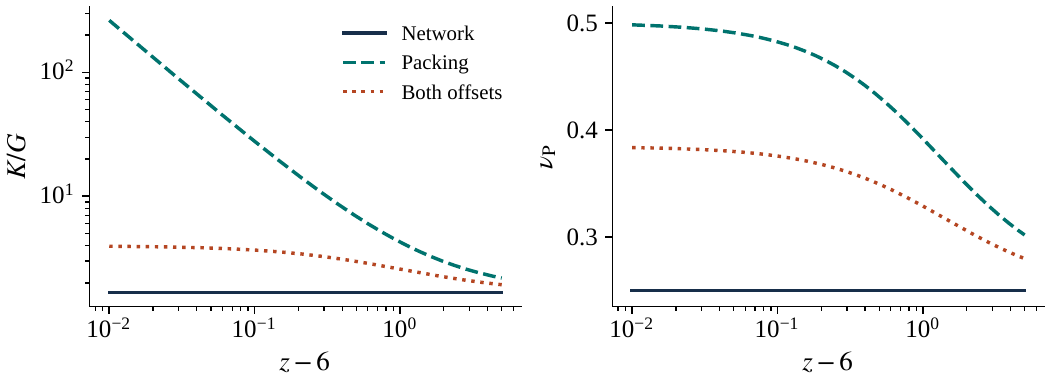}{3D predictions recalculated from Ref.~\cite{code}. The teal curves retain the bulk offset alone, as in the plots of Ref.~\cite{sch}. Dotted curves retain both offsets in its angular approximation.}

In the units used here the angular calculation \cite{sch,book} gives $K/S=\dz/18+0.087$ and $G/S=\dz/30+0.0218$. Neglecting the latter offset gives $K/G=5/3+2.61/\dz$. Retaining it gives a limiting $K/G\simeq3.99$ and $\nu_{\rm P}\simeq0.384$. Thus the small additive correction in shear is a singular approximation for a ratio. Its nonzero intercept limits the applicability of the closure asymptotically close to jamming.

\noindent\begin{minipage}{.48\linewidth}\includegraphics[width=\linewidth]{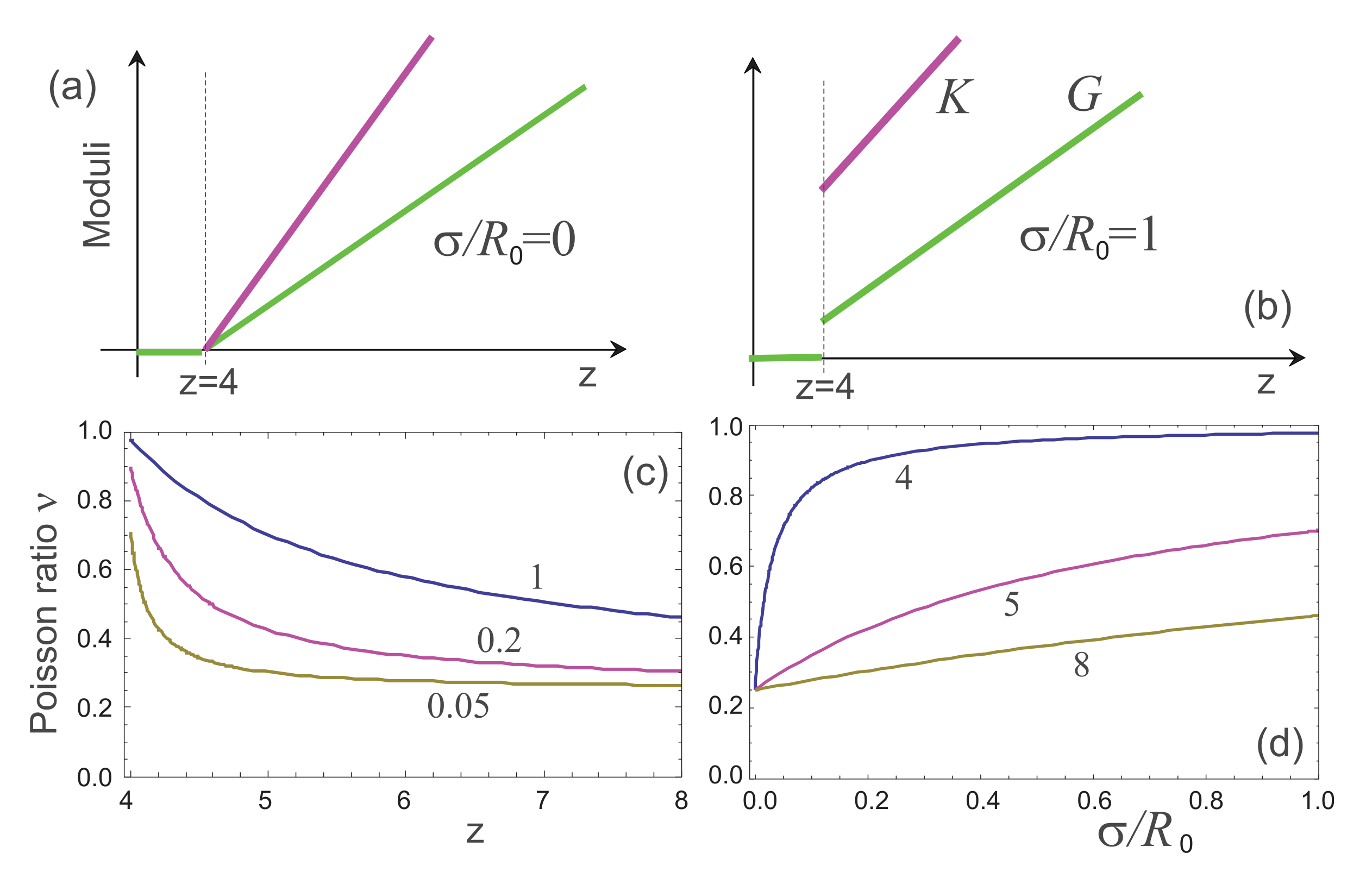}\end{minipage}\hfill
\begin{minipage}{.49\linewidth}\small\refstepcounter{figure}\textbf{Figure \thefigure.} Two-dimensional comparison from Zaccone and Terentjev \cite{zt}, Fig.~2. Panels (a,b) compare networks with packings. Panels (c,d) show how the Poisson ratio changes with coordination and exclusion. For an intrinsically 2D system $\lambda_{\rm L}=K-G$ and there is only one lateral strain. Repeating the calculation gives $\nu_{\rm P}=(K-G)/(K+G)$. Thus $K/G=2$ gives $1/3$, and $K/G\to\infty$ gives 1.\end{minipage}

\sub{What would we see in a tensile test?}
Suppose the specimen length increases by one part in a thousand. In the ideal network the two lateral dimensions each decrease by one part in four thousand. The volume thus increases by $5\times10^{-4}$ to first order. For a packing with $K/G=50$ the same axial strain gives a volume increment of only $3\times10^{-3}/151\simeq2.0\times10^{-5}$. In general $\Delta V/V=e(1-2\nu_{\rm P})$. Measuring this small difference between axial and transverse contributions becomes increasingly difficult as jamming is approached.

\pg{From a modulus to a pressure measurement}
A compressed emulsion provides a particularly instructive test. Imaging gives the number of neighbours, while the applied load gives a pressure. To compare with elasticity we have to integrate the bulk modulus. At fixed particle volume $\dd\phi/\phi=-\dd V/V$, so that
\begin{equation}
 K=-V\frac{\dd P}{\dd V}=\phi\frac{\dd P}{\dd\phi}.
\end{equation}
\fig{1}{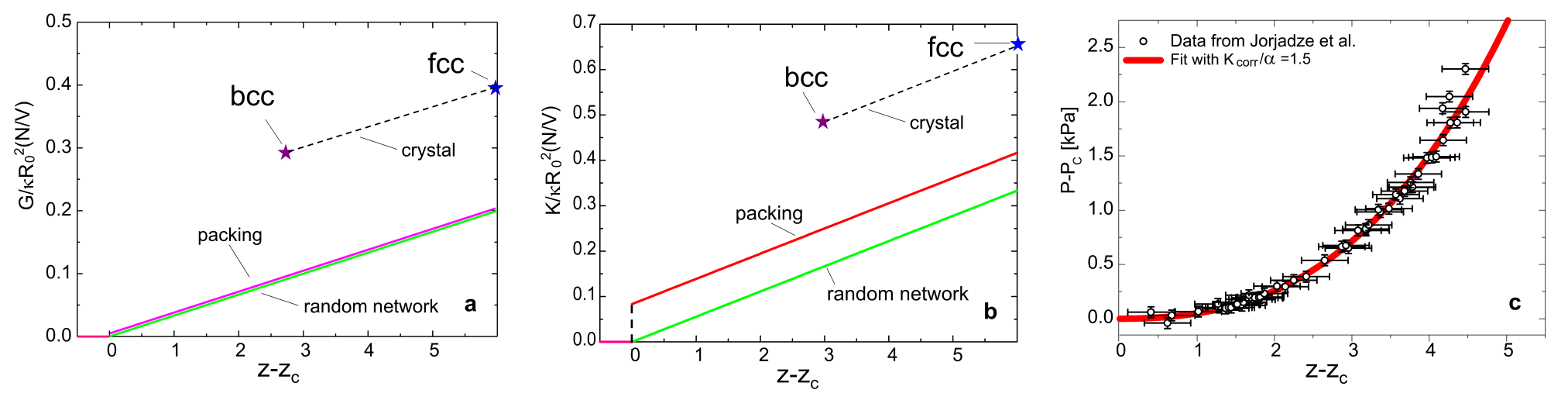}{Shear and compression predictions and emulsion pressure measurements. From Schlegel \textit{et al.} \cite{sch}, Fig.~2, CC BY 4.0. Experimental data from Jorjadze \textit{et al.} \cite{jor}. The abscissa in all panels is excess coordination.}
Put $x=z-6=z_0\sqrt{\phi-\phi_c}$, so $\dd\phi=2x\dd x/z_0^2$. The convention corresponding to Eq.~(14) of Ref.~\cite{sch} is $K/\phi=\alpha(x+r)$ with constant $r$. Direct integration from $x=0$ gives
\begin{equation}\label{emul}
 \Delta P=\frac{2\alpha}{z_0^2}\int_0^x(y+r)y\dd y
 =\alpha\underbrace{\frac{rx^2+2x^3/3}{z_0^2}}_{f(x)}.
\end{equation}
The leading term is quadratic in excess coordination when the bulk modulus jumps. If both moduli vanish linearly in $x$, the pressure increment starts as $x^3$. A constant offset in $K$ itself would instead contribute $K_{\rm corr}\ln(\phi/\phi_c)$.

\fig{.88}{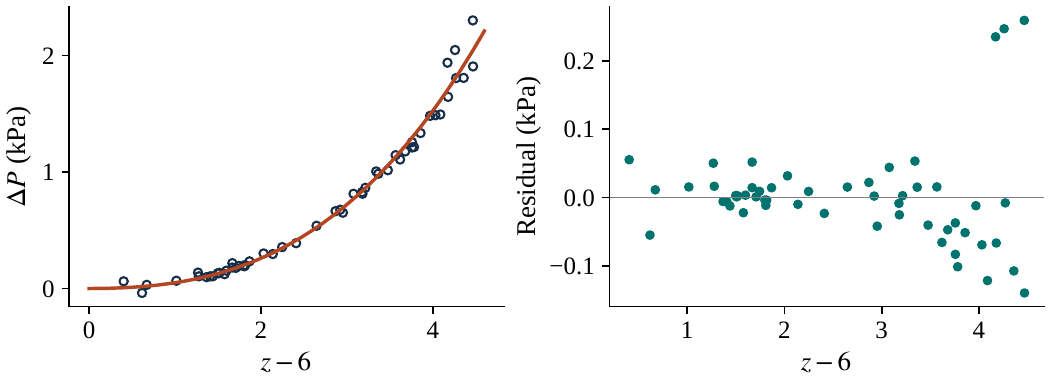}{Unweighted fit to 54 digitized marker centres from panel (c) above, and measured minus fitted increments. Error bars were not digitized. The residuals therefore illustrate scatter rather than statistical significance.}

With $z_0=10.6$ and $r=1.5$ fixed, minimizing $\sum_i[\Delta P_i-\alpha f(x_i)]^2$ gives $\alpha=\sum_i f_i\Delta P_i/\sum_i f_i^2=2.57$ kPa. This reconstruction \cite{code} differs from the $0.17$ kPa quoted in the original caption. At $x=4$, $f=0.593$ and the printed curve is near $1.51$ kPa. The quoted value would give $0.101$ kPa. We use the explicit convention in Eq.~(\ref{emul}) throughout. The original fitting inputs cannot be inferred uniquely from the artwork.

\pg{Viscoelasticity from the same force field}
Equation~(\ref{balance}) describes the limit in which the particles have time to relax after each strain increment. If the strain reverses before relaxation is complete, the net force is $\X\gamma-H\uu$ by Eq.~(\ref{energy}). We choose a drag proportional to velocity relative to the imposed affine flow. With identical masses $m$ and drag coefficient $\zeta$, the linear equation for the driven internal degrees of freedom is \cite{book,mil17}
\begin{equation}
 m\ddot{\uu}+\zeta\dot{\uu}+H\uu=\X\gamma(t),\qquad
 \sigma_{xy}=G_A\gamma-\X^T\uu/V .
\end{equation}
The stress follows by taking $V^{-1}\partial_\gamma U^{(2)}$ in Eq.~(\ref{energy}) at fixed $\uu$. We omit a direct viscous stress of the background medium. Projecting on $\mathbf v_p$ gives independent driven oscillators. With $\gamma(t)={\rm Re}\,\gamma_0 e^{i\omega t}$ the complex amplitude of mode $p$ is $\Xi_p\gamma_0/(\lambda_p-m\omega^2+i\zeta\omega)$. Dividing stress by strain yields
\begin{equation}\label{dynamic}
 G^*(\omega)=G_A-\frac1V\sum_p\frac{|\Xi_p|^2}{\lambda_p-m\omega^2+i\zeta\omega}.
\end{equation}
Multiplication by the complex conjugate gives, with $a_p=\lambda_p-m\omega^2$ and $b=\zeta\omega$,
\begin{equation}
 G'=G_A-\frac1V\sum_p\frac{|\Xi_p|^2a_p}{a_p^2+b^2},\qquad
 G''=\frac1V\sum_p\frac{|\Xi_p|^2b}{a_p^2+b^2}.
\end{equation}
For $\omega>0$ the dissipated energy per unit volume in one cycle is $\pi\gamma_0^2G''$ for real amplitude. The sign of $G''$ thus checks our Fourier convention. A scalar memory kernel replaces $\zeta\dot{\uu}$ by $\int_{-\infty}^t \zeta(t-t')\dot{\uu}(t')\dd t'$ and $\zeta$ by its one-sided Fourier transform in Eq.~(\ref{dynamic}) \cite{singh}. Its imaginary part also shifts $a_p$.

\fig{.92}{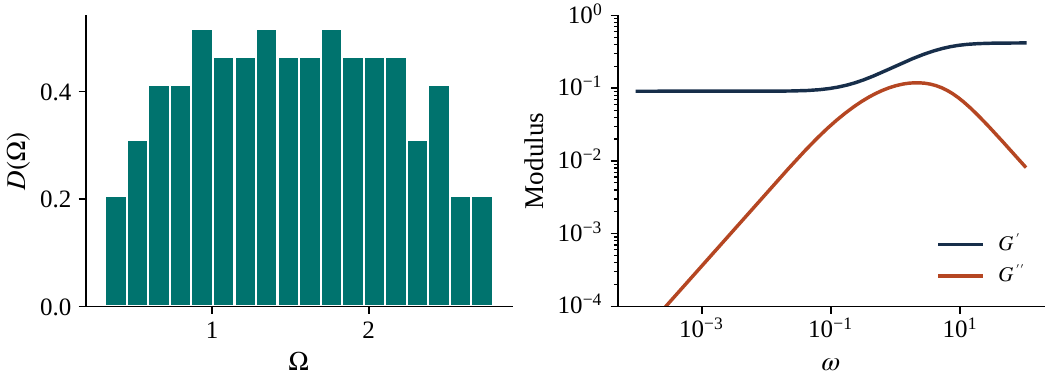}{Left, the 141 positive frequencies $\Omega_p=\sqrt{\lambda_p/m}$ of the embedded $N=48$, $z=8$, seed 7 network \cite{code} with $m=1$. Right, overdamped response from the same eigenvalues and shear projections with $\zeta=1$, omitting inertia. $\omega$ is the driving frequency.}

\sub{Which spectrum enters the experiment?}
Define $D(\Omega)=\sum_p\delta(\Omega-\Omega_p)/n_+$ with $n_+$ positive modes and let $\Gamma(\Omega)$ be the conditional mean of $|\Xi_p|^2$. The sum divided by $V$ becomes an integral with measure $(n_+/V)D(\Omega)\Gamma(\Omega)\dd\Omega$. A histogram of the frequencies alone loses the coupling to the imposed strain. For instance, a mode with $\Xi_p=0$ is absent from the rheological spectrum, however large the displacement along it might be under some other forcing.

\pg{Stress relaxation, creep and the square-root law}
To connect the frequency sweep to a time-domain experiment, neglect inertia in the equation of motion in Sec.~12 and apply a step $\gamma_0\Theta(t)$. A mode initially at rest solves $\zeta\dot u_p+\lambda_p u_p=\Xi_p\gamma_0$. Multiplying by $\exp(\lambda_p t/\zeta)$ and integrating from zero to $t$ gives $u_p=\Xi_p\gamma_0(1-e^{-s_pt})/\lambda_p$, where $s_p=\lambda_p/\zeta$. Thus, with $\Delta G_p=|\Xi_p|^2/(V\lambda_p)$,
\begin{equation}\label{step}
 G(t)=G_0+\sum_p\Delta G_p e^{-s_pt},\qquad
 G^*(\omega)=G_0+\sum_p\Delta G_p\frac{i\omega}{s_p+i\omega}.
\end{equation}
Here $G_0=G_A-\sum_p\Delta G_p$ is the equilibrium shear modulus. The initial value is $G_A$. These two limits fix the normalization of every term.

\sub{How a plateau produces a power law}
Take $m=\zeta=1$ in reduced units. To isolate the origin of the power law, assume that $D(\Omega)$ is approximately constant over a broad interval $[\Omega_*,\Omega_D]$ near jamming. The orientational calculation in Sec.~5 suggests $\Gamma\propto\Omega^2$. Thus the modulus weight per unit $\Omega$, $(n_+/V)D\Gamma/\Omega^2$, is approximately constant, say $W$, on $[\Omega_*,\Omega_D]$. Substitution of $y=\Omega\sqrt t$ gives
\begin{equation}
 G(t)-G_0\simeq\frac{W}{\sqrt t}\int_{\Omega_*\sqrt t}^{\Omega_D\sqrt t}e^{-y^2}\dd y
 \simeq\frac{W\sqrt\pi}{2\sqrt t},\qquad
 \Omega_D^{-2}\ll t\ll\Omega_*^{-2}.
\end{equation}
This is the origin of the exponent in Eqs.~(3.55)--(3.56) of Ref.~\cite{book}. In frequency space, putting $s=i\omega+0^+$, the corresponding integral is $W\sqrt{s}[\arctan(\Omega_D/\sqrt{s})-\arctan(\Omega_*/\sqrt{s})]$. Within the window it tends to $(\pi W/2)\sqrt{s}$. Since $\sqrt i=(1+i)/\sqrt2$, $G'-G_0$ and $G''$ are equal to leading order.

\fig{.86}{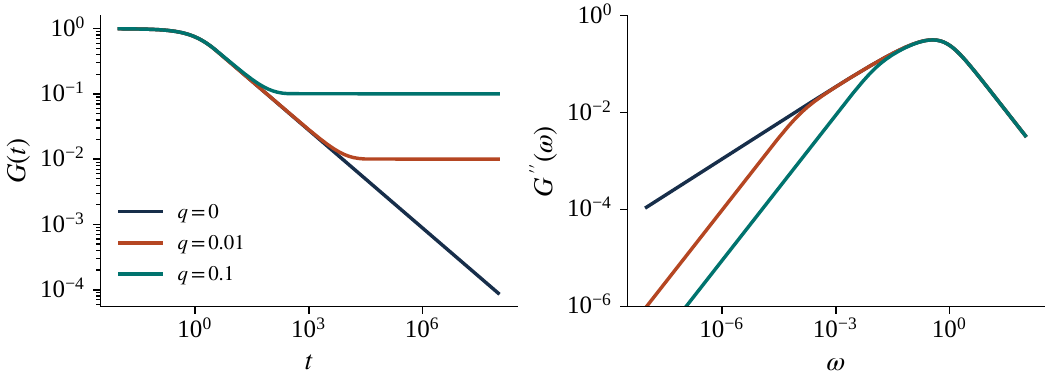}{Analytical illustration of the cutoff. Here $W=\Omega_D=1$, $q=\Omega_*$ and $G_0=q$. A finite $q$ truncates the power law. The curves are evaluations of the integrals, independent of the finite-network data in Fig.~13.}

\sub{What would a creep experiment measure?}
For a stress step $\sigma_0$ the compliance is $J(t)=\gamma(t)/\sigma_0$. By linear superposition $\sigma=G*\dot\gamma$ (time convolution), whence $\widetilde J(s)\widetilde G(s)=1/s^2$. If $G(t)=C/\sqrt t$ in the critical idealization, $\widetilde G=C\sqrt{\pi/s}$, and inversion gives $J(t)=2\sqrt t/(\pi C)$. Taking the reciprocal of $G(t)$ would miss the factor $2/\pi$. A solid with $G_0>0$ ultimately has $J(\infty)=1/G_0$.

\pg{Which soft modes are visible in a shear experiment?}
Consider two equally soft modes. Suppose the first moves the particles parallel to their local affine forces whereas the second moves them at right angles to these forces. A histogram of frequencies counts both modes equally. Under an imposed shear the second receives no work to linear order. This elementary observation is the physical content of the affine-force correlator.

\sub{The microscopic weight of a vibrational mode}
Following Milkus and Zaccone \cite{mil17}, project the force imbalance \emph{before} averaging over modes. For a narrow frequency interval $I$ containing $N_I$ modes, the shear correlator and the normalized vibrational density are estimated by
\begin{equation}
 \Gamma_{xy}(\Omega)=\frac{1}{N_I}\sum_{\Omega_p\in I}
 \left|\sum_i\X_{i,xy}\cdot\mathbf v_{p,i}\right|^2,\qquad
 D(\Omega)=\frac{N_I}{n_+\,|I|}.
\end{equation}
Here $\X_{i,xy}$ is the vector force on particle $i$ per unit engineering shear. Inserting a resolution of the identity in frequency in Eq.~(\ref{dynamic}) gives, in the continuum limit,
\begin{equation}
 \boxed{G^*(\omega)=G_A-\frac{n_+}{V}\int_0^\infty
 \frac{D(\Omega)\Gamma_{xy}(\Omega)}
 {m(\Omega^2-\omega^2)+i\zeta\omega}\dd\Omega .}
\end{equation}
In the overdamped step response the same projection yields
\[
 G(t)-G_0=\frac{n_+}{Vm}\int_0^\infty
 \frac{D(\Omega)\Gamma_{xy}(\Omega)}{\Omega^2}
 \exp[-m\Omega^2 t/\zeta]\dd\Omega .
\]
This explains the cancellation used in Sec.~13. A plateau in $D$ gives the half-power law only with the appropriate coupling. More generally, if $D\sim\Omega^\alpha$ and $\Gamma\sim\Omega^\beta$, rescaling $\Omega$ by $t^{-1/2}$ gives $G(t)-G_0\sim t^{-(\alpha+\beta-1)/2}$ within the scaling window, for $\alpha+\beta>1$. The case $\alpha=0$, $\beta=2$ gives the result of Ref.~\cite{mil17}. Here $G(t)$ denotes stress relaxation. The corresponding creep compliance follows by the convolution inversion in Sec.~13.

\fig{.91}{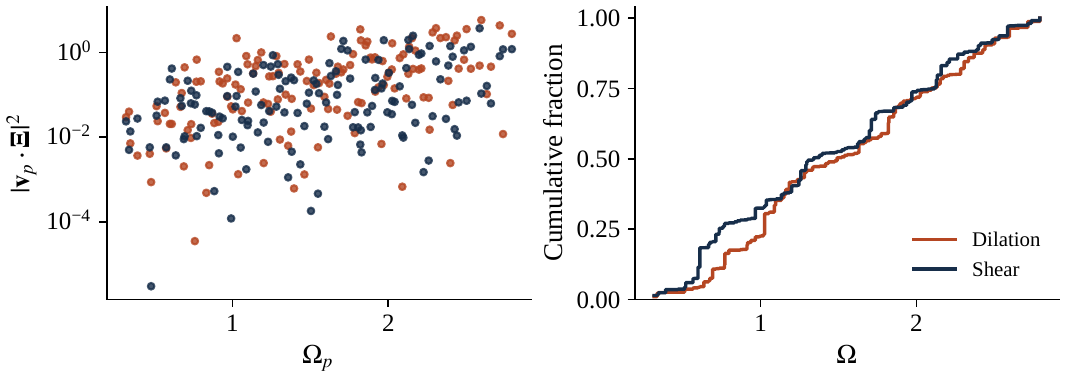}{One Hessian, two loadings. Each point is a mode of the network in Fig.~13. Left, squared affine-force projections for simple shear and dilation. Right, accumulated reductions in $G_{xy}$ and $K$ from modes up to $\Omega$, divided by their respective total reductions. For this comparison we use a single shear plane.}

Consider the modes below $\Omega=1$ in Fig.~15. They account for 32.4 per cent of the nonaffine reduction in simple shear and 22.5 per cent in dilation. Every eigenfrequency is identical in the two calculations. Only the imposed deformation, hence the affine force field, has changed.

\clearpage
\sub{Modulus and compliance near a single instability}
Tighe \cite{t11} treats a stress-driven system in which the macroscopic strain is itself a degree of freedom. His Eq.~(7) expresses the \emph{compliance} as a sum over relaxational modes weighted by their strain components and damping norms. In passing to Eq.~(8) the shear component is assumed statistically independent of the relaxation rate. The microscopic affine-force correlator of Ref.~\cite{mil17} does not enter this scaling argument explicitly. The distinction concerns both the observable and the eigenvectors used to represent it. Even in a scalar experiment, taking the reciprocal of a sum mixes its terms.

\sub{One internal coordinate is sufficient to see the difference}
Let $q$ denote the amplitude of a normalized internal mode of stiffness $\lambda$, and $\xi=\mathbf v\cdot\X$ its signed shear projection. Take a single overdamped coordinate with drag $\zeta$, no direct boundary dissipation and $G_A>0$. The harmonic energy and equations of motion are
\begin{equation}
 U=\tfrac12\lambda q^2-\xi q\gamma+\tfrac12VG_A\gamma^2,\qquad
 \zeta\dot q+\lambda q=\xi\gamma,\qquad
 \sigma=G_A\gamma-\xi q/V .
\end{equation}
For prescribed strain and zero initial conditions, Laplace transformation gives $q(s)=\xi\gamma(s)/(\lambda+\zeta s)$. For prescribed stress, solve the last equation for $\gamma$ and substitute into the equation for $q$. One obtains
\[
 \zeta\dot q+\underbrace{\left(\lambda-\frac{\xi^2}{VG_A}\right)}_{\lambda_\sigma}q
 =\frac{\xi}{G_A}\sigma .
\]
The boundary follows the internal motion and lowers its restoring stiffness. The two transfer functions are therefore
\begin{equation}
 G(s)=G_A-\frac{\xi^2/V}{\lambda+\zeta s},\qquad
 J(s)=\frac1{G(s)}=\frac1{G_A}+\frac{\xi^2/(VG_A^2)}{\lambda_\sigma+\zeta s}.
\end{equation}
Here $s=i\omega+0^+$ gives the oscillatory response. The modulus pole is at $-\lambda/\zeta$, whereas the compliance pole is at $-\lambda_\sigma/\zeta$, a zero of the modulus. The latter residue is $\xi^2/(V\zeta G_A^2)$. In general, at a simple zero $s_0$ of a scalar modulus the compliance residue is $1/G'(s_0)$, where the prime here denotes differentiation with respect to $s$.

\sub{A stress step and a strain step on the same specimen}
For $V=G_A=\zeta=\lambda=1$ and $\xi^2=0.9$, the two time constants differ by a factor of ten. Dividing each transfer function by $s$ and inverting gives
\[
 G(t)=0.1+0.9e^{-t},\qquad J(t)=1+9(1-e^{-0.1t}).
\]
At fixed stress stability is lost as $\lambda_\sigma\downarrow0$, even with finite $\lambda$. Conversely, if $\xi=0$ the mode is invisible in both experiments. A small stiffness alone does not determine the size of the signal.

For several internal modes with scalar drag the same argument gives a useful relation. At a simple zero $s_0$ of $G(s)$ away from the internal poles, Taylor expansion of $G(s)$ and inversion give
\[
 {\rm Res}_{s=s_0} J(s)=
 \left[\frac{\zeta}{V}\sum_p\frac{|\Xi_p|^2}{(\lambda_p+\zeta s_0)^2}\right]^{-1}.
\]
Even a single compliance pole may therefore carry information about many microscopic projections. This expression assumes the drag law of Sec.~12.

The isolated slow mode near yielding studied by Nakai and Otsuki \cite{nakai} motivates this example. The example illustrates the distinction between loading protocols without assuming their full damping law. Near jamming a whole band of modes can contribute, and the frequency dependence of the affine-force correlator must then be retained in the microscopic calculation.

\pg{A calculation to reproduce and extend}
The \href{https://github.com/ZacconeAlessio/Nonaffine-Elasticity-and-Jamming}{accompanying repository} \cite{code} contains the notebook \href{https://colab.research.google.com/github/ZacconeAlessio/Nonaffine-Elasticity-and-Jamming/blob/main/Jamming.ipynb}{\texttt{Jamming.ipynb}}. The following example recovers a single point before any averaging over networks. The units are $\kappa=m=1$, $V=N$.
\begin{small}
\begin{verbatim}
import numpy as np
from elasticity import network, response, geometry
x, edges, L = network(N=48, z=8, seed=7)
r = response(x, edges, L)
B, n, lengths, V = geometry(x, edges, L)
assert r["nullity"] == 3
assert np.allclose(r["G"], r["GA"] - r["GNA"])
assert np.allclose(r["K"], r["KA"] - r["KNA"])
a = lengths*n[:, 0]*n[:, 1]
u = r["u"][:, 1]
assert np.allclose(B.T @ (a + B @ u), 0)
print(r["GA"], r["GNA"], r["G"], r["K"])
\end{verbatim}
\end{small}
The result is $G=0.420041-0.329107=0.090934$ and $K=0.700068-0.587576=0.112493$. These are raw moduli. For comparison with Fig.~6 we divide by $S=30G_A/z$. The last assertion checks force balance in the $xy$ channel alone. The code reports the isotropic average of five channels for $G$.

\sub{Three exercises with solutions}
\textit{1. Which modes control the viscosity?} Expand Eq.~(\ref{step}) at frequencies smaller than all nonzero rates. The coefficient of $i\omega$ is
\begin{equation}
 \label{eta}\eta_{\rm eff}=\lim_{\omega\to0}\frac{G''}{\omega}
 =\frac{\zeta}{V}\sum_p\frac{|\Xi_p|^2}{\lambda_p^2}
 =\frac{\zeta}{V}\left\|\frac{\partial\uu^{\rm NA}}{\partial\gamma}\right\|^2.
\end{equation}
It contains one more inverse stiffness than the static correction \cite{visc}. With the plateau approximation of Sec.~13 this coefficient scales as $1/\Omega_*$ in reduced units. In a solid it is a loss coefficient around a fixed minimum. Extrapolation to the steady flow viscosity below jamming would require the driven contact dynamics and their coupling to soft modes.

\textit{2. Remove one bond.} If the rank stays fixed, $N_s$ decreases by one. In the independent-direction ensemble the mean shear modulus falls by $\kappa R_0^2/(15V)$ in 3D. A particular bond can have a much larger or smaller effect depending on the self stress it removes.

\textit{3. Change the forcing.} Replace a shear extension by $R_b/3$ and repeat the equilibrium test using column zero of \texttt{u}. For a packing with one positive self stress, the compression overlap adds coherently. Randomly reversing contact directions destroys this coherence even if the contact count stays exactly the same.

\pg{Concluding remarks}

How can a packing of frictionless spheres sustain a pressure increment and yet offer a vanishingly small resistance to shear? We can now appreciate why this question, with which we started the present tutorial, cannot be answered by counting contacts alone. For harmonic repulsions the stiffness of each contact remains finite upon approaching jamming from above. In fact, the Born--Huang calculation gives a shear modulus as large as $(N/V)\kappa R_0^2/5$ at $z=6$.

The crucial point in the derivation is that mechanical equilibrium has to be satisfied by \emph{each} particle upon deforming the solid. In an isotropic disordered solid the forces generated by the affine deformation average to zero, whereas the work done by these forces in displacing the particles towards their new equilibrium positions is, in general, finite. One can appreciate the quantitative importance of this distinction by going back to Eq.~(\ref{zsr3}). At the isostatic point the work done internally per unit volume is precisely equal, within the random-network calculation, to the energy density supplied by the external shear. This cancellation accounts for the vanishing of the shear modulus and yields, upon increasing the connectivity, the absolute value of the modulus in terms of microscopic quantities \cite{zsr}.

Why does the same cancellation fail to occur upon compressing a packing of spheres? Consider, for example, two neighbours situated on opposite sides of a given particle. Upon compression they exert forces which tend to cancel one another already in the affine configuration. There is correspondingly less energy to be released by nonaffine displacements. The fact that two neighbours cannot occupy the same region of space thus has a direct bearing on a macroscopic elastic constant \cite{zt,sch}. Equation~(\ref{proj}) gives a complementary interpretation of this result. The contact forces which equilibrate the packing under pressure have a large projection onto the bond extensions produced by a volume change.

A particularly interesting possibility in this connection is offered by concentrated emulsions \cite{jor}. From the measured positions and radii of the droplets one could reconstruct the contact network at successive values of the packing fraction. With an independently measured force law between two droplets, one could then calculate both $K$ and $G$ on the very same configurations and compare them with $\phi\,\dd P/\dd\phi$ and the low-frequency shear modulus, respectively. It would be particularly instructive to measure also the displacements of the individual droplets under a small shear. Indeed, combining Eqs.~(\ref{balance}) and (\ref{relax}) we have
\[
 G_A-G=\lim_{\gamma\to0}\frac{1}{V\gamma}
 \sum_i\X_i\cdot\uu_i^{\rm NA}(\gamma).
\]
Thus, upon subtracting the affine displacement from the measured displacement of each droplet, one could determine how much each droplet contributes to the softening of the emulsion. The same analysis applied to the sphere packings of Fig.~5 would help establish to what extent the discrepancy in that figure can be traced back to the angular correlations discussed in Sec.~6.

A further application concerns the calculation of the viscoelastic properties of polymer glasses from atomistic simulations \cite{mil17,singh}. In this case the Hessian and the affine force field can both be computed by differentiating the same interatomic potential, including the intramolecular interactions. It is instructive to compare Eqs.~(\ref{modes}) and (\ref{eta}). For a frequency-independent microscopic friction, a mode enters the nonaffine correction to the static modulus with a factor $1/\lambda_p$, and the low-frequency loss coefficient with a factor $1/\lambda_p^2$, in both cases multiplied by the same squared projection $|\Xi_p|^2$. Hence a relatively small change in the low-frequency part of the spectrum upon varying, e.g., the degree of cross-linking, could have a pronounced effect on dissipation while leaving the static modulus nearly unchanged.

Finally, it would be interesting to follow the evolution of this projection as a glass is sheared towards a plastic instability \cite{nakai}. Does the incipient rearrangement become more readily detectable in a macroscopic experiment solely because its eigenvalue decreases, or does the coupling of the mode to the applied shear itself increase? By following the two quantities independently along the same sequence of mechanically equilibrated configurations, one should be able to answer this question directly.

\clearpage
\small
\noindent\textbf{Computational material.} The \href{https://zacconealessio.github.io/}{research website} links to the software in Ref.~\cite{code}. The companion scripts \texttt{calculate.py} and \texttt{plots.py} generate the extra ensemble averages and the original diagrams and plots in this tutorial. Digitized points represent the resolution of the printed figures. Figures 8 and 11 are reproduced under \href{https://creativecommons.org/licenses/by/4.0/}{CC BY 4.0}.

\end{document}